\documentclass[12pt,a4paper]{article}
\usepackage[margin=0.8in]{geometry}
\usepackage[T1]{fontenc}
\usepackage{lmodern}
\usepackage{amsmath,amssymb,amsthm}
\usepackage[colorlinks=true,
            linkcolor=blue,
            citecolor=blue,
            urlcolor=blue]{hyperref}
\usepackage{url}
\newtheorem{theorem}{Theorem}[section]
\newtheorem{lemma}[theorem]{Lemma}
\newtheorem{claim}[theorem]{Claim}
\newtheorem{proposition}[theorem]{Proposition}
\newtheorem{corollary}[theorem]{Corollary}
\theoremstyle{definition}
\newtheorem{definition}[theorem]{Definition}
\theoremstyle{remark}
\newtheorem{remark}[theorem]{Remark}
\newcommand{\zone}{\{0,1\}}
\newcommand{\bits}{\{0,1\}}
\newcommand{\D}{\mathsf{D}}
\newcommand{\UC}{\mathsf{UC}}
\newcommand{\AND}{\mathsf{AND}}
\newcommand{\OR}{\mathsf{OR}}

\newcommand{\dist}{\operatorname{dist}_H}

\newcommand{\fcs}{f_{\textup{CS}}}

\newtheorem{observation}[theorem]{Observation}
\newtheorem{note}[theorem]{Note}
\newcommand{\wt}{\operatorname{wt}}

\title{\vspace{-1.5em}Optimal Hardness Condensation Bounds in the Query Model}

\author{Chandrima Kayal\footnote{Email:{\tt kayal@irif.fr\\
The research is supported by the French PEPR integrated project EPiQ 
(ANR-22-PETQ-0007) and ANR Grant FLITTLA (ANR-21-CE48-0023).}}\\
Universit\'e Paris Cit\'e, CNRS, IRIF, Paris, France}
\date{}
\begin{document}
\maketitle
\vspace{-2em}
%\begin{abstract}
\begin{abstract}
Hardness condensation by restrictions asks whether
a Boolean function $f:\zone^n\to\zone$ can be restricted
to $\Theta(\mathcal M(f))$ variables while preserving
its complexity with respect to a measure $\mathcal M$
up to a constant factor. G\"o\"os et al.\ (STOC 2024)
answered this question in the negative for deterministic
query complexity, establishing a condensation exponent
of $3/4$. Kayal et al.\ (CCC 2026) subsequently improved
this exponent to $2/3$ and showed that an exponent of
$1/2$ is always achievable.

In this work, we close this gap up to polylogarithmic
factors. More generally, for every complexity measure
$\mathcal M\in\{\mathsf D,\mathsf R,\mathsf R_0,
\mathsf{UC},\mathsf{UC}_{\min}\}$, we construct a family
of Boolean functions $f$ such that every restriction
$\rho$ leaving $O(\mathcal M(f))$ variables free satisfies
\[
    \mathcal M(f|_\rho)
    =\widetilde O\left(\mathcal M(f)^{1/2}\right).
\]
Together with the positive bounds of Kayal et al.,
our results establish the optimal condensation exponent
for $\mathsf D$, $\mathsf{UC}$ and $\mathsf{UC}_{\min}$,
up to polylogarithmic factors.

Our construction is based on a modification of the
cheat-sheet framework in which certificate descriptions
are encoded with large pairwise Hamming distance.
As an application, we establish a near-quadratic
separation between randomized sabotage complexity and
the maximum distributional query complexity over
product distributions, improving upon a polynomial
separation of Sanyal (STACS 2024). Furthermore, our
restriction bound extends this separation to a class
of distributions allowing correlations within
independent blocks of input variables.
\end{abstract}

\section{Introduction}

Hardness condensation is a paradigm in complexity theory
that aims to transform a computational problem into one
on fewer input variables while retaining a substantial
fraction of its original complexity. The idea was
introduced by Buresh-Oppenheim and Santhanam~\cite{BOS06}
in the context of circuit lower bounds and has subsequently
been explored in other models of computation.

Recently, G\"o\"os, Newman, Riazanov and Sokolov~\cite{GNRS24}
initiated a study of hardness condensation in the query
model, where the transformation is restricted to fixing
a subset of the input variables to constants. Let
$\mathcal M$ be a complexity measure of Boolean functions.
Given a function $f:\zone^n\to\zone$, the natural question
is whether one can find a restriction
$\rho:[n]\to\{0,1,\ast\}$ satisfying
\(
    |\rho^{-1}(\ast)|=\Theta(\mathcal M(f))
\)
such that $\mathcal M(f|_\rho)=\Theta(\mathcal M(f))$.
A complexity measure $\mathcal M$ is said to condense
losslessly if such a restriction exists for every
Boolean function $f$.

While measures such as sensitivity and polynomial degree
condense losslessly, the situation is different for
several other well-known complexity measures.
G\"o\"os et al.~\cite{GNRS24} showed that there exists a
Boolean function $f$ such that for every restriction
$\rho$ leaving $O(\mathsf D(f))$ variables free,
\[
    \mathsf D(f|_\rho)
    =\widetilde O(\mathsf D(f)^{3/4}).
\]
Subsequently, Kayal et al.~\cite{KKN+26} improved the
exponent from $3/4$ to $2/3$. They also established
incondensability results for several other decision
tree measures.

Complementing their negative results, Kayal et al.\
showed that for every Boolean function $f$, there
exists a restriction $\rho$ leaving
$\Theta(\mathsf D(f))$ variables free such that
\[
    \mathsf D(f|_\rho)=\Omega(\sqrt{\mathsf D(f)}).
\]
Thus, the optimal exponent for condensation of
deterministic query complexity was known to lie
between $1/2$ and $2/3$.

In this work, we close this gap up to polylogarithmic
factors. Furthermore, we establish analogous
incondensability results for randomized query complexity
and unambiguous certificate complexity. As an application
of our construction, we also obtain a near-quadratic
separation between randomized query complexity and
the maximum distributional query complexity over
product distributions.

\section{Our Results}
%Kayal et al.~\cite{KKN+26} show that deterministic query complexity cannot in general be preserved to within an exponent greater than $2/3$ by restricting to a number of variables proportional to the original complexity (up to logarithmic factors). They also establish a universal square-root condensation guarantee for $\D$ and $\UC$, among other measures. We modify their cheat-sheet construction to obtain a matching upper bound, up to logarithmic factors, for the complexity of the restricted function. Here and throughout, $\log$ denotes logarithm to base two.

%Or\\

We first present an improved example for the
incondensability of deterministic query complexity.
The same construction also yields incondensability
results for randomized and unambiguous certificate
complexity.
\begin{theorem}\label{thm:main}
For every complexity measure
\(
    \mathcal M\in\{\D,\mathsf R,\mathsf R_0,\UC_0,\UC\},
\)
there exists a family of Boolean functions
$F\colon\zone^n\to\zone$ with
$\mathcal M(F)=\widetilde{\Theta}(n^\alpha)$
for some constant $0<\alpha<1$,
such that, for every restriction
$\rho\colon[n]\to\{0,1,\ast\}$ with
$|\rho^{-1}(\ast)|=O(\mathcal M(F))$, we have
\(
    \mathcal M(F|_\rho)
    \leq\D(F|_\rho)
    =\widetilde O\left(\mathcal M(F)^{1/2}\right).
\)
\end{theorem}

%The main observation for the upper bound is that if two distinct valid encodings of a certificate are consistent with a restriction, then many coordinates of the encoding must be unrestricted. We can therefore separate the cells whose proposed certificates are determined by the restriction, and deal with the remaining cells using pairwise certificate conflicts. For the $\UC_0$ lower bound, we consider inputs on which every cheat-sheet cell is disabled. A certificate must either constrain the address or assign coordinates in many cells. Unambiguity makes the former costly on average.
% Or\\
 
Together with the positive condensation bounds
of~\cite{KKN+26}, Theorem~\ref{thm:main} determines
the optimal condensation exponent for $\mathsf D$
and $\mathsf{UC}$, up to polylogarithmic factors.
For $\mathsf R$ and $\mathsf R_0$, it improves the
previously known negative bounds.

By a slight modification of our construction,
we obtain a similar result for minimum unambiguous
certificate complexity.

\begin{corollary}\label{cor:selector}
There exists a family of Boolean functions
$g\colon\zone^n\to\zone$ with
$\UC_{\min}(g)=\widetilde{\Theta}(n^\alpha)$
for some constant $0<\alpha<1$, such that, for each
$\mathcal M\in\{\UC_1,\UC_{\min}\}$ and every restriction
$\rho\colon[n]\to\{0,1,\ast\}$ with
$|\rho^{-1}(\ast)|=O(\mathcal M(g))$, we have
\(
    \mathcal M(g|_\rho)
    \leq\D(g|_\rho)
    =\widetilde O\left(\mathcal M(g)^{1/2}\right).
\)
\end{corollary}
In particular, this resolves the question of lossless
condensation for $\mathsf{UC}_{\min}$ and establishes
the optimal exponent up to polylogarithmic factors.

\subsection{Application to Distributional Query Complexity}

We next give an application of our construction
to the study of distributional query complexity.

Recall that by Yao's minimax principle, the randomized
query complexity of a Boolean function $f$ is given by
\[
    \mathsf R(f)=\max_\mu\mathsf D^\mu(f),
\]
where $\mathsf D^\mu(f)$ denotes the distributional
query complexity of $f$ with respect to $\mu$ and the
maximum is over all distributions on the inputs of $f$.

A natural question is how much of the randomized query
complexity of a function can be witnessed by product
distributions. In this context, Sanyal~\cite{Sanyal25}
studied the measure
\[
    \mathsf D^{\mathrm{prod}}(f)
    =\max_{\mu\text{ product}}\mathsf D^\mu(f),
\]
and showed that, for every total Boolean function $f$,
\(
    \mathsf{RS}(f)
    =\widetilde{\Omega}(\mathsf D^{\mathrm{prod}}(f)),
\)
where $\mathsf{RS}$ denotes the randomized sabotage
complexity introduced in~\cite{BK18}. \cite{Sanyal25} also exhibited a polynomial separation between
these measures using the complete binary NAND tree.
As an application of our construction, we improve this
separation to a near-quadratic one.

\begin{theorem}\label{thm:prod-separation}
There exists a family of total Boolean functions
$F:\zone^n\to\zone$ such that, for every
\(
    \mathcal M\in
    \{\mathsf R,\mathsf{RS},\mathsf R^{\mathrm{prod}}\},
\)
we have, 
\(
    \mathcal M(F)
    =\widetilde{\Theta}
    \left(\mathsf D^{\mathrm{prod}}(F)^2\right).
\)
\end{theorem}

Here $\mathsf R^{\mathrm{prod}}$ denotes the randomized
query complexity for product distributions introduced
in~\cite{Sanyal25}.

Our restriction bound further allows us to extend
this separation to distributions admitting correlations
among groups of input variables. In particular, even
if the input variables are partitioned into independent
blocks of polylogarithmic size, with arbitrary
dependencies within each block, the distributional
query complexity of our function remains at most
$\widetilde O(\sqrt{\mathsf R(F)})$.

\begin{note}

Our construction also provides an example where
correlations across large groups of input variables
are necessary to witness the randomized query
complexity of the function.
Interestingly, our distributional upper bound extends
beyond product distributions. It allows arbitrary
correlations among the address variables and a subset
of the cheat-sheet variables, provided that the remaining
cheat-sheet variables are jointly independent of this block.
Even when this subset contains $O(k^2)$ variables, the
distributional complexity remains $O(k\log^2 k)$.
This stronger conclusion follows from our improved
hardness condensation bound and exploits the distance
property of our certificate encoding
(see Observation~\ref{obs:correlated}).

\end{note}
\subsection{Proof Ideas}

\paragraph{Incondensability of deterministic query complexity.}
The constructions used in~\cite{GNRS24,KKN+26} to
establish incondensability of deterministic query
complexity are based on the cheat-sheet version of
the Tribes function. In particular, \cite{KKN+26}
obtain an improved bound by choosing different arities
for the $\mathsf{AND}$ and $\mathsf{OR}$ gates.

Our construction also uses the cheat-sheet
framework~\cite{ABK16}. However, we consider the
balanced Tribes function
\(
    f=\mathsf{AND}_k\circ\mathsf{OR}_k
\)
and modify the way in which certificates of $f$
are represented in the cheat-sheet cells. The main idea is to encode each $1$-certificate of $f$
so that the encodings of any two distinct certificates
differ in a constant fraction of their coordinates.
The length of an encoding remains $O(k\log k)$.

Consider a restriction $\rho$ leaving $L$ variables
free. We call a certificate field ambiguous if two
distinct valid encodings agree with the coordinates
fixed by $\rho$. By the distance property of the
encoding, every ambiguous field contains
$\Omega(k\log k)$ free variables. Consequently, at
most $O(L/(k\log k))$ cheat-sheet cells contain an
ambiguous field.

Our query algorithm proceeds in two parts.
In the first part, we eliminate the cells containing
ambiguous fields. Using the fact that two distinct
cheat-sheet cells claim certificates corresponding
to different addresses, we can rule out at least
one of them using $O(\log k)$ queries. In the second part, every remaining positive field
has a unique candidate certificate description.
We can therefore adapt the popular-variable argument
of~\cite{GNRS24,KKN+26} to identify a candidate
cheat-sheet cell efficiently.

Combining the two parts gives the following bound
on the deterministic query complexity of the
restricted function:
\[
    \mathsf D(F|_\rho)
    =O\left(k\log^2 k+\frac{L}{k}\right).
\]
Since the unrestricted function has deterministic
query complexity $\widetilde{\Theta}(k^2)$, we obtain
the desired condensation exponent of $1/2$.

\paragraph{Randomized and unambiguous certificate complexity.}
The restriction algorithm bounds the deterministic
query complexity of the restricted function, and
hence also bounds its randomized and unambiguous
certificate complexity. It therefore suffices to
establish suitable lower bounds on these measures
for the unrestricted function.

For randomized query complexity, we use a
hard distribution exploiting the difficulty of
identifying the correct cheat-sheet cell.

For unambiguous certificate complexity, the
difficulty lies in establishing a lower bound on
$\mathsf{UC}_0$. In particular, the existence of
small unambiguous $1$-certificates also implies
that the degree of the cheat-sheet function is
small. We overcome this difficulty by establishing
a separate lower bound on $\mathsf{UC}_0$.

%\paragraph{Application to distributional query complexity.}An important feature of our restriction algorithm is that whenever it accepts, it also identifies the valid cheat-sheet cell. We exploit this property to design an efficient distributional query algorithm. Under a product distribution, we independently sample an assignment to the cheat-sheet variables and appl ur restriction algorithm with these variables fixed. If the algorithm identifies a valid cheat-sheet cell, we verify the same cell on the original input. Since the address of the valid cheat-sheet cell depends only on the inputs to the copies of the base function, the error probability of this algorithm is at most $1/4$. Averaging over the sampled assignment gives the desired deterministic distributional algorithm. The more general restriction bound allows us to extend this argument to certain correlated distributions as well.

\paragraph{Application to distributional query complexity.}
The key observation is that whenever our restriction
algorithm accepts, it also identifies the correct
cheat-sheet address. Given a product distribution,
we independently sample a cheat-sheet assignment $Y'$
and simulate the restriction algorithm on $(X,Y')$,
keeping the address part $X$ unchanged.
If the simulation accepts, the validity of the
identified cell determines the correct address, which
depends solely on $X$. Thus, it suffices to verify the
corresponding cell in the original cheat-sheet
assignment $Y$. If the simulation rejects, we simply
output $0$. Consequently, an error occurs only when
the sampled input evaluates to $0$ while the original
input evaluates to $1$. Using the independence of
$Y$ and $Y'$ conditioned on $X$, we bound the
probability of this event by $1/4$. Our restriction
bound therefore yields an efficient distributional
query algorithm.

%\section{Techniques}
\section{Preliminaries}

For a partial assignment $\pi$, let $|\pi|$ be the number of coordinates
it fixes. An input is consistent with $\pi$ if it agrees with all the
fixed coordinates. Two partial assignments are incompatible if they
fix opposite values at some common coordinate. A $b$-certificate
for $h$ is a partial assignment that forces $h=b$.

\begin{definition}[Unambiguous certificate complexity]
A family $\mathcal U$ of $b$-certificates for a Boolean function $h$
is unambiguous if its members are pairwise incompatible and every
input in $h^{-1}(b)$ is consistent with a member of $\mathcal U$.
Let $\UC_b(h)$ be the minimum of
$\max_{\pi\in\mathcal U}|\pi|$ over such families. Set
\[
 \UC(h)=\max\{\UC_0(h),\UC_1(h)\},\qquad
 \UC_{\min}(h)=\min\{\UC_0(h),\UC_1(h)\}.
\]
\end{definition}

The leaf certificates of a deterministic decision tree form an
unambiguous family for each output value. In particular,
$\UC_b(h)\le\UC(h)\le\D(h)$. Both $\UC_b$ and $\D$ are
nonincreasing under restrictions. For a fixed restriction $\rho$,
a decision tree for $h|_\rho$ may use the fixed values of $\rho$
without queries. Computation on these values and on query answers
is free in the query model.

 We will need the \emph{cheat-sheet} framework of \cite{ABK16} which we introduce now.

\begin{definition}[Cheat-sheet version of a function]
\label{defi:cheat-sheet}
Fix a power of two $t$ and let $\ell=\log t$.
Let $f:\zone^n\to\zone$ be a function such that
every minimal certificate of $f$ admits a description
using at most $m$ bits. We pad these descriptions to
length $m$ whenever necessary.

Define the cheat-sheet version of $f$ as
\[
    \fcs:\zone^{n\ell+t(1+m\ell)}\to\zone.
\]

The input to $\fcs$ consists of
$X=(x_1,\ldots,x_\ell)$, where each $x_i\in\zone^n$,
and $t$ cheat-sheet cells
$Y=(Y_\alpha)_{\alpha\in\zone^\ell}$.

Each cheat-sheet cell is of the form
\(
    Y_\alpha=(e_\alpha,y_{\alpha,1},\ldots,
    y_{\alpha,\ell}),
\)
where $e_\alpha\in\zone$ is an enable bit and
$y_{\alpha,i}\in\zone^m$ is a certificate description.

We say that $Y_\alpha$ is valid if $e_\alpha=1$
and, for every $i\in[\ell]$, $y_{\alpha,i}$ describes
an $\alpha_i$-certificate consistent with $x_i$.

Define $\fcs(X,Y)=1$ if and only if the cell
indexed by $f(x_1)\cdots f(x_\ell)$ is valid.
\end{definition}

\section{Construction of the function}

 We take as the base function
\[
 f=\AND_k\circ\OR_k,\qquad
 f(x)=\bigwedge_{j\in[k]}\bigvee_{v\in[k]}x_{j,v},
 \quad x\in\bits^{k\times k}.
\]
We refer to the $k$ copies of $\OR_k$ as rows. A $1$-certificate
for $f$ can be described by a vector $u=(u_1,\ldots,u_k)\in[k]^k$
such that $x_{j,u_j}=1$ for all $j\in[k]$. A $0$-certificate
can be described by a row index $j\in[k]$ such that $x_{j,v}=0$
for all $v\in[k]$. Using the canonical binary representation of $[k]$ with $q = \lceil \log_2 k \rceil$ bits (mapping each element into $\{0,1\}^q$), the descriptions take $d = kq$ and $q$ bits, respectively. For the sake of notational simplicity let us take $k$ to be power of $2$, and $q = \log_2 k$.

Beyond the canonical binary encoding of integers, we use a special encoding of certificates, established in the following lemma. We first fix two pieces of notation. For a binary vector $x \in \{0,1\}^n$, let $\wt(x)$ denote its Hamming weight, i.e., the number of nonzero entries (number of $1$'s) in $x$. For two vectors $x, y \in \{0,1\}^n$, let $\dist(x, y)$ denote their Hamming distance, i.e., the number of coordinates in which they differ. 
%Apart from canonical encoding of a number we will describe a special encoding of certificates in the following lemma. We will be needing some notations for that. $\mathrm{wt}(x)$ denotes the Hamming weight of a binary vector $x \in \{0,1\}^n$, that is, the number of nonzero entries (number of $1$'s) in $x$. Also, the Hamming distance between two encodings equals the Hamming weight of their difference denoted by $\mathrm{dist}_H(\cdot,\cdot)$.

\begin{lemma}[Encodings of certificate descriptions]\label{lem:enc}
For every $d\ge1$, there exists a map
$P\colon\bits^d\to\bits^{16d}$ such that
\[
 \dist(P(u),P(v))\ge4d\qquad\text{for all }u\ne v.
\]
We say that $y\in\bits^s$, where $s=17d$, is a valid encoding
if $y=E(u):=(u,P(u))$ for some $u\in\bits^d$.
Thus the first $d$ bits describe the certificate itself and any
two distinct valid encodings differ in at least $\delta s$
coordinates, where $\delta=4/17$.
\end{lemma}
\begin{proof}
Choose a uniformly random matrix $A\in\bits^{d\times16d}$
and set $P(u)=uA$ over $\mathbb F_2$. For a fixed nonzero
$w\in\bits^d$, the bits of $wA$ are independent and unbiased.
The Hoeffding bound gives
\[
 \Pr[\wt(wA)\le4d]\le e^{-2d}.
\]
Taking a union bound over the $2^d-1$ nonzero values of $w$,
the probability of any such event is at most
$(2^d-1)e^{-2d}<1$. Thus a matrix exists for which
$\wt(wA)>4d$ for every $w\ne0$. For $u\ne v$,
$\dist(P(u),P(v))=\wt((u-v)A)>4d$, as required.
\end{proof}

%Fix an encoding $E$ from Lemma~\ref{lem:enc} with $d=kq$ and
%$s=17kq$. Recall Definition~\ref{defi:cheat-sheet}. We start with $f$ on $k^2$ many bits, $m = 17kq$, In the following we use $t$ cheat-sheet cells, where $t$
%is a power of two, and write $\ell= \log t$. We will set $t=k^2$
%for our main result.

Recall Definition~\ref{defi:cheat-sheet}.
Let $f=\AND_k\circ\OR_k$, where $k=2^q$.
Fix an encoding $E$ from Lemma~\ref{lem:enc}
with $d=kq$ and $m=17kq$.
We identify each vector $u\in[k]^k$ with its
binary representation in $\zone^{kq}$.

\begin{definition}[Cheat-sheet function with encoded certificates]
\label{def:cs}

Fix a power of two $t$ and let $\ell=\log t$.
We define the cheat-sheet function
\[
    \fcs:\zone^{k^2\ell+t(1+m\ell)}\to\zone
\]
as follows.

The input to $\fcs$ consists of
$X=(x_1,\ldots,x_\ell)$, where each
$x_i\in\zone^{k\times k}$ is an input to $f$,
and $t$ cheat-sheet cells
$Y=(Y_\alpha)_{\alpha\in\zone^\ell}$.

Each cheat-sheet cell is of the form
\(
    Y_\alpha=(e_\alpha,y_{\alpha,1},\ldots,
    y_{\alpha,\ell}),
\)
where $e_\alpha\in\zone$ is an enable bit and
$y_{\alpha,i}\in\zone^m$ is a certificate description.

For each $i\in[\ell]$, the description
$y_{\alpha,i}$ is interpreted as follows.

\begin{itemize}
    \item If $\alpha_i=0$, the first $q$ bits
    of $y_{\alpha,i}$ describe a row $j\in[k]$.
    The description is accepted if
    $(x_i)_{j,v}=0$ for every $v\in[k]$.
    The remaining bits of $y_{\alpha,i}$ are ignored.

    \item If $\alpha_i=1$, then $y_{\alpha,i}$
    must be a valid encoding $E(u)$ of a vector
    $u=(u_1,\ldots,u_k)\in[k]^k$.
    The description is accepted if
    $(x_i)_{j,u_j}=1$ for every $j\in[k]$.
\end{itemize}

We say that a cheat-sheet cell $Y_\alpha$ is valid
if $e_\alpha=1$ and all its certificate descriptions
are accepted.

Define $\fcs(X,Y)=1$ if and only if the cheat-sheet
cell indexed by $f(x_1)\cdots f(x_\ell)$ is valid.

\end{definition}

Observe that if a cell $Y_\alpha$ is valid, then
$f(x_i)=\alpha_i$ for every $i\in[\ell]$.
Consequently, at most one cheat-sheet cell is valid
on any input, and $\fcs(X,Y)=1$ if and only if there
exists a valid cheat-sheet cell.

%For our main result, we set $t=k^2$.

For our main result, we set $t=k^2$.
Consequently, the input length of $\fcs$ is
\(
    N=k^2\ell+t(1+m\ell)
     =\Theta(k^3\log^2 k),
\)
since $\ell=2\log k$ and $m=17k\log k$.

\section{Complexity of the unrestricted function}

\paragraph{Deterministic Query Complexity}
The bounds on the deterministic query complexity of $\fcs$
follow from standard arguments for cheat-sheet
functions~\cite{ABK16,KKN+26}.
For completeness, and in view of the modifications
to the construction, we include the proof here.

%The bounds on the deterministic query complexity of $\fcs$
%follow from arguments in \cite{KKN+26}, and the cheat sheet construction~\cite{ABK16}. For completeness,
%and since we have slightly modified their cheat-sheet
%construction, we include the proof here.
\begin{proposition}\label{prop:base}
$\D(f)=k^2$.
\end{proposition}
\begin{proof}
Recall that $f=\AND_k\circ\OR_k$, and we view each input to $f$ as a $k\times k$ matrix.
For each row, answer zero on its first $k-1$ queried positions
and one on its last position. As long as a row is incomplete,
the partially assigned matrix has completions with both values
of $f$: fill every incomplete row with at least one $1$ to obtain
$f=1$, or fill one incomplete row with zeros to obtain $f=0$.
This adversary forces all $k^2$ queries.
\end{proof}

\begin{lemma}
\label{lem:D}
For $t=k^2$, the function $\fcs$ (of Definition~\ref{def:cs} ) satisfies
\(k^2\le\D(\fcs)\le O(k^2\log k).\)
\end{lemma}
\begin{proof}
For the lower bound, use the adversary from
Proposition~\ref{prop:base} independently on the copies of $f$
in the address part. Answer all cheat-sheet queries with zero.
After fewer than $t=k^2$ queries, none of the address bits is
determined and at least one cell, say $Y_\alpha$, has no queried
coordinate. We can complete the matrices so that  \(a(X)=(f(x_1),\ldots,f(x_\ell))= \alpha\).
Then we can complete the untouched cell to be valid by inserting
appropriate certificate encodings and setting its enable bit to
one. Alternatively we can set its enable bit to zero. The two
completions agree with every query answer and give opposite values
of $\fcs$.

For the upper bound, evaluate the $\ell$ copies of $f$ and then
verify the selected cell. Its enable bit and fields can be checked
using at most $1+\ell(s+k)$ queries. Indeed, a positive field
requires at most $s$ queries to check its encoding and $k$ queries
to check the claimed witnesses, while a negative field requires
at most $q+k$ queries. Thus
$\D(\fcs)\le\ell k^2+1+\ell(s+k)=O(k^2\log k)$.
\end{proof}

%===============================================================================%

\paragraph{Randomized Query Complexity}
\begin{lemma}\cite{ABK16}\label{lem:randomized-lower}
Let $t=k^{20}$. Then
\(
 \mathsf{R}(\fcs)=\widetilde{\Omega}(k^2).
\)
\end{lemma}

\begin{proof}
Recall that $f=\AND_k\circ\OR_k$ and
$\mathsf{R}(f)=\Theta(k^2)$.
Since $\ell=\log t=10\log(k^2)$, the lower-bound
argument of~\cite[Lemma~6]{ABK16} applies to our
construction.

Indeed, the argument only requires that an all-zero
cheat-sheet cell is invalid and that, for every input
to the underlying copies of $f$, the addressed cell
can be filled with valid certificates.
Both properties are preserved by our modified
encoding. Hence,
\(
 \mathsf{R}(\fcs)
 =\Omega\left(\frac{\mathsf{R}(f)}{\ell^2}\right)
 =\widetilde{\Omega}(k^2).
\)
\end{proof}

\begin{remark}
For the proof of our main theorem, the lower bound
obtained from~\cite{ABK16} suffices. In Appendix~\ref{app:randomized},
we give a direct proof establishing the stronger bound
$\mathsf{R}(\fcs)=\Omega(k^2)$ even when $t=k^2$.
This removes the logarithmic loss and reduces the
number of cheat-sheet cells required.
\end{remark}
%\paragraph{Remark.}
%In Appendix~\ref{app:randomized}, there is a direct proof
%showing that even with $t=k^2$ cheat-sheet cells,
%$\mathsf{R}(\fcs)=\Omega(k^2)$.
%This removes the logarithmic loss incurred in applying
%the lower-bound argument of~\cite{ABK16} and also allows
%us to use fewer cheat-sheet cells. 

%For our main result, we set $t=k^2$.
% The input
%length is $N=\ell k^2+t(1+\ell s)$.

%=========================================================================%

\paragraph{Unambiguous Certificate Complexity}
\begin{claim}
\label{cl:determined-copy}
Let $C$ be a $0$-certificate of $\fcs$ consistent
with an input $(X,0)$, where all cheat-sheet bits are zero.
If $|C|<t$, then $C$ determines the value of $f(x_i)$
for at least one $i\in[\ell]$.
\end{claim}

\begin{proof}
Suppose otherwise. Then, for every $i\in[\ell]$, the
partial assignment induced by $C$ on $x_i$ admits
both a $0$-input and a $1$-input of $f$ as completions.
Since the copies of $f$ are on disjoint sets of variables,
every address $\alpha\in\{0,1\}^{\ell}$ can be realized
by a completion of the address variables consistent with $C$.

Since $|C|<t$, there exists a cheat-sheet cell $Y_\alpha$
none of whose variables are fixed by $C$.
Complete each $x_i$ consistently with $C$ so that
$f(x_i)=\alpha_i$. Fill $Y_\alpha$ with valid encoded
certificates for these completions and set its enable
bit to $1$, while leaving all other cheat-sheet bits zero.

The resulting input is consistent with $C$ and evaluates
to $1$ under $\fcs$, contradicting the fact that $C$
is a $0$-certificate.
\end{proof}

\begin{lemma}
\label{lem:uc0-lower}
Let $\fcs$ be the cheat-sheet function of
Definition~\ref{def:cs} with $t$ cheat-sheet cells.
Then
\[
 \UC_0(\fcs)\geq \min\{t,k^2\}.
\]
In particular, for $t=\Omega(k^2)$, we have
$\UC_0(\fcs)=\Omega(k^2)$.
\end{lemma}

\begin{proof}
Suppose, towards a contradiction, that there exists an
unambiguous family of $0$-certificates for $\fcs$ of
width $w<\min\{t,k^2\}$.

Set all cheat-sheet bits to zero. Since $\fcs(X,0)=0$
for every $X$, the restriction of this family to the
address variables induces a partition $\mathcal P$
of the address space into subcubes of codimension at
most $w$. For each subcube $C\in\mathcal P$, let $p_C$ denote its
indicator polynomial. Since each subcube fixes at
most $w$ variables, we have $\deg(p_C)\leq w$.
Moreover, by unambiguity,
\(
 \sum_{C\in\mathcal P}p_C(X)=1
\)
for every input $X$. Consider the polynomial
\(
 P(X)=\prod_{i=1}^{\ell}f(x_i).
\)
Recall that $f=\AND_k\circ\OR_k$ has degree $k^2$.
Since the copies of $f$ are on disjoint sets of
variables, we have $\deg(P)=\ell k^2$.

Multiplying the above identity by $P(X)$, we obtain
\begin{equation}
\label{eq:uc0-poly}
 P(X)=\sum_{C\in\mathcal P}p_C(X)P(X).
\end{equation}

By Claim~\ref{cl:determined-copy}, every subcube
$C\in\mathcal P$ determines the value of $f(x_i)$
for some $i\in[\ell]$. We consider two cases.
\begin{itemize}
    \item If $C$ determines $f(x_i)=0$, then
    $p_C(X)P(X)=0$ for every $X$.

    \item If $C$ determines $f(x_i)=1$, then
    \(
      p_C(X)P(X)
      =p_C(X)\prod_{j\in[\ell]\setminus\{i\}}f(x_j).
    \)
    Thus, after multilinearization, the degree of
    this polynomial is at most
    \(
      w+(\ell-1)k^2<\ell k^2.
    \)
\end{itemize}

Consequently, every summand on the right-hand side
of~\eqref{eq:uc0-poly} has degree strictly less than
$\ell k^2$, whereas the left-hand side has degree
exactly $\ell k^2$. This contradicts the uniqueness of
the multilinear polynomial representation of a
Boolean function.

Hence, $\UC_0(\fcs)\geq\min\{t,k^2\}$.
\end{proof}

\begin{remark}\label{rem:degree}
The proof of Lemma~\ref{lem:uc0-lower} uses the degree of the base
function, the completeness of the certificate representation,
and the disjointness of the cheat-sheet cells. The distance
property of the encoding is used only in the restriction
bound below.

Observe that $\UC_1(\fcs)\leq 1+\ell(s+k)$.
Indeed, a $1$-certificate specifies the entire accepting
cell and the claimed input certificate bits.
These certificates are pairwise incompatible, since
distinct accepting cells force different addresses,
and distinct contents of the same cell disagree on
at least one fixed bit. Consequently,
\(
 \deg(\fcs)\leq\UC_1(\fcs)=O(k\log^2 k)
\)
for $t=k^{O(1)}$.
Thus, the usual lower bound $\UC_0(\fcs)\geq\deg(\fcs)$
is not sufficient to establish Lemma~\ref{lem:uc0-lower}.
Our proof instead exploits the degree of the polynomial
$\prod_{i=1}^{\ell}f(x_i)$.
\end{remark}

%=====================================================================%

\section{Complexity after restriction}

Fix a restriction $\rho\colon[N]\to\{0,1,\ast\}$
with $L=|\rho^{-1}(\ast)|$.

Recall that there are $t=k^2$ cheat-sheet cells
indexed by $\alpha\in\zone^\ell$, where $\ell=\log t$.
Each cheat sheet cell
\(
    Y_\alpha=(e_\alpha,y_{\alpha,1},\ldots,y_{\alpha,\ell})
\)
consists of an enable bit $e_\alpha$ and $\ell$ certificate
descriptions $y_{\alpha,i}\in\zone^m$, where $m=17kq$.

We give a query algorithm that maintains a set $\mathcal V$
of alive cells, i.e., cells that have not yet been ruled out
by the algorithm.
Initially, $\mathcal V$ contains all $t$ cheat-sheet cells.
A cell is removed from $\mathcal V$ only if the restriction
and the query answers obtained so far imply that it cannot
be valid.

For each cell $Y_\alpha$, we refer to $y_{\alpha,i}$
as a \emph{positive field} if $\alpha_i=1$, since it is
intended to describe a $1$-certificate for $x_i$.

For each positive field $y_{\alpha,i}$ ($i \in [\ell]$), define
\[
    W_{\alpha,i}=
    \{u\in[k]^k : E(u)\text{ agrees with all the bits
    of }y_{\alpha,i}\text{ fixed by }\rho\}.
\]
Thus, $W_{\alpha,i}$ is the set of witness vectors whose
encodings are consistent with the restriction $\rho$
on the field $y_{\alpha,i}$.
%All these sets are determined by the restriction alone, so can be computed without querying the unset variables.
 If $W_{\alpha,i}=\varnothing$, remove $Y_\alpha$ from $\mathcal V$.
Call a remaining positive field \emph{determined} if
$|W_{\alpha,i}|=1$ and \emph{ambiguous} if $|W_{\alpha,i}|\ge2$. For a \emph{determined} field, there is a unique witness vector
$u\in[k]^k$ whose encoding is consistent with $\rho$.
Although we know this witness vector without making any
queries, we still need to verify that the unset bits
of the field agree with $E(u)$.
%A determined field specifies a unique description conditional on its encoding being valid. Its actual bits may still form an invalid encoding. 

Note that acceptance of a single field does not guarantee
the validity of the entire cheat-sheet cell. To establish
its validity, we need to ensure that all $\ell$ fields
are accepted and that the enable bit is set to $1$.

We first establish some properties of our construction
that will be used in the query algorithm.

\begin{claim}\label{cl:elimination}
Let $\fcs$ be the cheat-sheet function of
Definition~\ref{def:cs}, obtained from
$f=\AND_k\circ\OR_k$.
Fix a restriction $\rho\colon[N]\to\{0,1,\ast\}$
with $L=|\rho^{-1}(\ast)|$.

Recall that $\fcs$ has $t=k^2$ cheat-sheet cells,
each containing $\ell=\log t$ fields of length
$m=17kq$, where $q=\log k$.
Let $\mathcal V$ denote the set of alive cells
at any stage of the query algorithm.
Then the following statements hold.

\begin{enumerate}
    \item[(i)] The total number of ambiguous positive
    fields across all cheat-sheet cells is at most
    $L/(\delta m)$, where $\delta m$ is the lower bound on the pairwise Hamming distance guaranteed by Lemma~\ref{lem:enc}.

    \item[(ii)] Given any two distinct alive cells
    $Y_\alpha,Y_\beta\in\mathcal V$, at least one
    of them can be shown to be invalid by making
    at most $2q+1$ queries to the unset variables.

    \item[(iii)] Fix $i\in[\ell]$ and let
    $\mathcal V_1\subseteq\mathcal V$ be a set of
    alive cells such that $\alpha_i=1$ for every
    $Y_\alpha\in\mathcal V_1$.
    Suppose that the positive field $y_{\alpha,i}$
    of every cell $Y_\alpha\in\mathcal V_1$
    is determined under $\rho$.

    Then, by making $O(k\log(t+1))$ queries to
    the unset variables, we can either establish
    that $f(x_i)=1$ or show that every cell in
    $\mathcal V_1$ is invalid.
\end{enumerate}
\end{claim}

\begin{proof}

\noindent\textbf{(i)}
Consider an ambiguous positive field $y_{\alpha,i}$.
By definition, there exist distinct witness vectors
$u,v\in W_{\alpha,i}$.
Since both $E(u)$ and $E(v)$ are consistent with $\rho$,
by Lemma~\ref{lem:enc}, the field $y_{\alpha,i}$
must contain at least $\delta m$ unset bits.
As different fields occupy disjoint sets of variables,
the total number of ambiguous positive fields
is at most $L/(\delta m)$.

\medskip
\noindent\textbf{(ii)}
Since $\alpha\ne\beta$, there exists an $i\in[\ell]$
such that $\alpha_i\ne\beta_i$.
Without loss of generality, assume that
$\alpha_i=0$ and $\beta_i=1$.

Query the first $q$ bits of $y_{\alpha,i}$ to determine
the row $j\in[k]$ specified by its $0$-certificate
description. Next, query the $q$ bits of the prefix of
$y_{\beta,i}$ that specify the witness column $v\in[k]$
in row $j$.

Finally, query $(x_i)_{j,v}$.
If the answer is $1$, then $Y_\alpha$ cannot be valid.
If the answer is $0$, then $Y_\beta$ cannot be valid.
Thus, using at most $2q+1$ queries, we can eliminate
at least one of the two cells.

\medskip
\noindent\textbf{(iii)}
Let $\mathcal R=\mathcal V_1$ be the set of remaining
candidate cells.
For each $Y_\alpha\in\mathcal R$, let $u^{(\alpha)}$
be the unique witness vector in $W_{\alpha,i}$.

Consider a row $j$ of $x_i$ for which we have not yet
observed a $1$. By the pigeonhole principle, there exists a popular
variable $(x_i)_{j,v}$, for some $v\in[k]$, which appears
in the certificate descriptions of at least
$|\mathcal R|/k$ cells in $\mathcal R$. We query this popular variable.
%We query this popular variable( say  $(x_i)_{j,v})$.
%By the pigeonhole principle, there exists a column
%$v\in[k]$ such that $u^{(\alpha)}_j=v$ for at least
%$|\mathcal R|/k$ cells in $\mathcal R$.

\begin{itemize}
    \item If the answer is $1$, then row $j$ is known
    to contain a $1$.

    \item If the answer is $0$, remove every cell
    $Y_\alpha\in\mathcal R$ for which
    $u^{(\alpha)}_j=v$, since its $i$th field cannot
    be accepted.
\end{itemize}

We repeat this procedure until either every row of
$x_i$ is known to contain a $1$, in which case
$f(x_i)=1$, or $\mathcal R=\varnothing$.

There can be at most $k$ queries answered $1$, since
each such query establishes the existence of a $1$
in a previously unverified row.
Moreover, each query answered $0$ eliminates at least
a $1/k$ fraction of the remaining cells.
Thus, after $z$ queries answered $0$, we have
\[
    |\mathcal R|
    \leq t\left(1-\frac{1}{k}\right)^z
    \leq te^{-z/k}.
\]
Consequently, after $O(k\log(t+1))$ queries answered
$0$, no candidate cell remains unless the procedure
has already terminated.

Hence, the total number of queries is
$O(k\log(t+1))$.
\end{proof}

Note that arguments similar to the one used in
part (iii) appear in~\cite{GNRS24,KKN+26}.

\begin{lemma}\label{lem:restriction}
Let $\fcs$ be the cheat-sheet function of
Definition~\ref{def:cs}.
For every restriction $\rho\colon[N]\to\{0,1,\ast\}$
with $L=|\rho^{-1}(\ast)|$, we have
\[
    \D(\fcs|_\rho)
    =O\left(k\log^2 k+\frac{L}{k}\right).
\]
\end{lemma}

\begin{proof}
Recall that initially $\mathcal V$ consists of all
cheat-sheet cells, except those containing a positive
field $y_{\alpha,i}$ with $W_{\alpha,i}=\varnothing$.

The query algorithm consists of two parts.

\paragraph{Part 1. Removing cells with ambiguous fields.}

Let $\mathcal B\subseteq\mathcal V$ be the set of cells
containing at least one ambiguous positive field.
By Claim~\ref{cl:elimination}(i), we have
\(
    |\mathcal B|\leq \frac{L}{\delta m}.
\)

Repeatedly apply Claim~\ref{cl:elimination}(ii)
to two distinct cells in $\mathcal B$ and remove
the cell shown to be invalid from both $\mathcal B$
and $\mathcal V$.
This leaves at most one cell in $\mathcal B$ and
requires at most
\(
    O\left(\frac{L(q+1)}{m}\right)
\)
queries, since $\delta$ is a constant.

If a cell remains in $\mathcal B$, we verify its
validity by querying its enable bit, the certificate
descriptions in all its $\ell$ fields, and the
corresponding certificate variables in the address part.
If the cell is valid, the algorithm outputs $1$.
Otherwise, we remove it from $\mathcal V$.

This verification requires at most $1+\ell(m+k)$
queries. Thus, the total number of queries made
in the first part is
\[
    O\left(\frac{L(q+1)}{m}+\ell(m+k)+1\right).
\]

If the algorithm has not terminated, all cells
in $\mathcal B$ have been removed from $\mathcal V$.
Since $\mathcal B$ contained every alive cell having
at least one ambiguous positive field, every positive
field of every remaining cell in $\mathcal V$
is determined.
%If the algorithm has not terminated, every positive field of every remaining cell in $\mathcal V$ is determined.

\paragraph{Part 2. Identifying a candidate cell.}

We now process the $\ell$ address positions
one at a time.
For each $i\in[\ell]$, let
\(
    \mathcal V_1=
    \{Y_\alpha\in\mathcal V:\alpha_i=1\}.
\)

Observe that for every cell $Y_\alpha\in\mathcal V_1$,
the field $y_{\alpha,i}$ is positive and, by the first
part of the algorithm, is determined. Thus, we know
the unique possible witness vector for the $i$th field
of every cell in $\mathcal V_1$.
We can therefore apply Claim~\ref{cl:elimination}(iii).

%Since every positive field of every remaining cell is determined, we can apply Claim~\ref{cl:elimination}(iii) to $\mathcal V_1$.

If the procedure establishes that $f(x_i)=1$,
we remove every cell $Y_\alpha\in\mathcal V$
with $\alpha_i=0$.
Otherwise, every cell in $\mathcal V_1$ is shown
to be invalid and is removed from $\mathcal V$.

In either case, all the remaining cells agree on
their $i$th address bit.

By Claim~\ref{cl:elimination}(iii), each iteration
requires $O(k\log(t+1))$ queries.
Hence, after $\ell$ iterations, at most one cell
remains in $\mathcal V$, and the total number of
queries made in these iterations is
$O(\ell k\log(t+1))$.

If $\mathcal V=\varnothing$, the algorithm outputs $0$.
Otherwise, it verifies the validity of the remaining
cell and outputs $1$ if and only if the cell is valid.
This final verification requires at most
$1+\ell(m+k)$ queries.

%\paragraph{Correctness.}

The correctness of the algorithm follows from the fact
that a cheat-sheet cell is removed from $\mathcal V$
only when it is shown to be invalid.
Since $\fcs=1$ if and only if there exists a valid
cheat-sheet cell, verifying the only remaining
candidate cell suffices.

\paragraph{Query complexity.}

Adding the query complexities of the two parts, we obtain
\[
    \D(\fcs|_\rho)
    =O\left(
        \frac{L(q+1)}{m}
        +\ell k\log(t+1)
        +\ell(m+k)+1
    \right).
\]
Recall that $t=k^2$, $\ell=2\log k$, $q=\log k$,
and $m=17k\log k$.
Substituting these values, we obtain
\[
    \D(\fcs|_\rho)
    =O\left(\frac{L}{k}+k\log^2 k\right).
\]
\end{proof}

\paragraph{Observation.}
Although we have set $t=k^2$ in the above construction,
the proof of Lemma~\ref{lem:restriction} works for any
number $t$ of cheat-sheet cells, where $t$ is a power of two.
Indeed, the cost of eliminating cells with ambiguous
encodings is independent of $t$.
The dependence on $t$ arises only in processing the
$\log t$ address positions and verifying the remaining cells.
For an arbitrary $t$, the proof gives
\[
 \D(\fcs|_\rho)
 = O\left(\frac{L}{k}
 + k\log k\log t
 + k\log^2 t\right).
\]
In particular, for any $t=k^{O(1)}$, we have
\(
 \D(\fcs|_\rho)
 = O\left(k\log^2 k+\frac{L}{k}\right).
\)
We will use this observation in establishing the
incondensability of randomized query complexity.

\begin{proof}[Proof of Theorem~\ref{thm:main}]
We consider the following cases.

\paragraph{(i) Deterministic query complexity.}
Set $t=k^2$, so that $\ell=2\log k$ and
$N=\Theta(k^3\log^2 k)$.
By Lemma~\ref{lem:D}, we have
\[
    k^2\leq\D(\fcs)\leq O(k^2\log k).
\]
Fix a restriction $\rho$ with
$L=|\rho^{-1}(\ast)|=O(\D(\fcs))$.
In particular, $L=O(k^2\log k)$.
By Lemma~\ref{lem:restriction}, we obtain
\begin{align*}
    \D(\fcs|_\rho)
    &=O\left(\frac{L}{k}+k\log^2 k\right)\\
    &=O(k\log^2 k)\\
    &=\widetilde O\left(\sqrt{\D(\fcs)}\right).
\end{align*}

\paragraph{(ii) Randomized query complexity.}
Set $t=k^{20}$, so that $\ell=20\log k$ and
$N=\Theta(k^{21}\log^2 k)$.
By Lemma~\ref{lem:randomized-lower} and the inequalities
relating deterministic and randomized query complexities,
we have
\[
    \widetilde{\Omega}(k^2)
    \leq\mathsf R(\fcs)
    \leq\mathsf R_0(\fcs)
    \leq\D(\fcs)
    =O(k^2\log k).
\]
Let $\mathcal M\in\{\mathsf R,\mathsf R_0\}$ and fix
a restriction $\rho$ with
$L=|\rho^{-1}(\ast)|=O(\mathcal M(\fcs))$.
Since $t$ is polynomial in $k$, the observation
following Lemma~\ref{lem:restriction} gives
\begin{align*}
    \mathcal M(\fcs|_\rho)
    &\leq\D(\fcs|_\rho)\\
    &=O\left(\frac{L}{k}+k\log^2 k\right)\\
    &=O(k\log^2 k)\\
    &=\widetilde O\left(\sqrt{\mathcal M(\fcs)}\right),
\end{align*}
where the last two equalities follow from
$\mathcal M(\fcs)=\widetilde{\Theta}(k^2)$.
This establishes the result for both bounded-error
and zero-error randomized query complexities.

\paragraph{(iii) Unambiguous certificate complexity.}
Set $t=k^2$.
By Lemma~\ref{lem:uc0-lower} and Lemma~\ref{lem:D},
\[
    k^2\leq\UC_0(\fcs)
    \leq\UC(\fcs)
    \leq\D(\fcs)
    =O(k^2\log k).
\]
Let $\mathcal M\in\{\UC_0,\UC\}$ and fix a restriction
$\rho$ with $L=|\rho^{-1}(\ast)|=O(\mathcal M(\fcs))$.
By Lemma~\ref{lem:restriction}, we have
\begin{align*}
    \mathcal M(\fcs|_\rho)
    &\leq\D(\fcs|_\rho)\\
    &=O\left(\frac{L}{k}+k\log^2 k\right)\\
    &=O(k\log^2 k)\\
    &=\widetilde O\left(\sqrt{\mathcal M(\fcs)}\right).
\end{align*}
This completes the proof.
\end{proof}

\paragraph{Minimum unambiguous certificate complexity}
The condensation bound for $\mathsf{UC}_{\min}$ is a corollary of Theorem~\ref{thm:main}. We will give the details below:

Recall that
\(
    \mathsf{UC}_{\min}(f)
    =\min\{\mathsf{UC}_0(f),\mathsf{UC}_1(f)\}.
\)

Although $\mathsf{UC}_0(\fcs)=\Omega(k^2)$,
a $1$-input to $\fcs$ admits an unambiguous
certificate obtained by specifying the entire
valid cheat-sheet cell and the corresponding
certificate variables in the address part.

Indeed, certificates corresponding to distinct
cells are incompatible, since they force distinct
addresses. Certificates corresponding to different
contents of the same cell are also incompatible.
Thus,
\[
    \mathsf{UC}_1(\fcs)
    \leq 1+\ell(m+k)=O(k\log^2 k).
\]

To obtain a lower bound on both
$\mathsf{UC}_0$ and $\mathsf{UC}_1$, we consider
the following modification of $\fcs$.

\begin{lemma}\label{lem:ucmin}
Let $\fcs$ be the cheat-sheet function of
Definition~\ref{def:cs} with $t=k^2$.
Define $g:\zone^{N+1}\to\zone$ by
\(
    g(b,X,Y)=b\oplus\fcs(X,Y),
\)
where $b\in\zone$ is an additional input bit.
Then
\(
    k^2\leq\mathsf{UC}_{\min}(g)
    \leq\mathsf D(g)=O(k^2\log k).
\)
Moreover, for every restriction
$\rho\colon[N+1]\to\{0,1,\ast\}$ with
$L=|\rho^{-1}(\ast)|$, we have
\[
    \mathsf D(g|_\rho)
    =O\left(k\log^2 k+\frac{L}{k}\right).
\]
\end{lemma}

\begin{proof}
By definition, $g(b,X,Y)=1$ if and only if either
$b=0$ and $\fcs(X,Y)=1$, or $b=1$ and $\fcs(X,Y)=0$.
Therefore, fixing $b=0$ gives the function $\fcs$,
whereas fixing $b=1$ gives its complement
$\overline{\fcs}$.

Since unambiguous certificate complexity is
non-increasing under restrictions, we have
\(
    \mathsf{UC}_0(g)
    \geq\mathsf{UC}_0(\fcs)\geq k^2.
\)
Similarly,
\(
    \mathsf{UC}_1(g)
    \geq\mathsf{UC}_1(\overline{\fcs})
    =\mathsf{UC}_0(\fcs)\geq k^2.
\)
Consequently,
\(
    \mathsf{UC}_{\min}(g)\geq k^2.
\)

On the other hand, querying $b$ and computing
$\fcs$ gives,
\(
    \mathsf D(g)
    \leq 1+\mathsf D(\fcs)
    =O(k^2\log k).
\)

Now fix an arbitrary restriction $\rho$ leaving
$L$ variables unset. Let $\rho'$ denote the
restriction induced by $\rho$ on the variables
of $\fcs$.

The algorithm queries $b$ if it is unset and
computes $\fcs|_{\rho'}$ using
Lemma~\ref{lem:restriction}.
Since $\rho'$ leaves at most $L$ variables unset,
we obtain
\(
    \mathsf D(g|_\rho)
    \leq 1+\mathsf D(\fcs|_{\rho'})
    =O\left(k\log^2 k+\frac{L}{k}\right).
\)
This completes the proof.
\end{proof}

\section{Application of our Construction}

\begin{definition}[Distributional query complexity]
Let $f:\zone^n\to\zone$ be a Boolean function and $\mu$
be a distribution over $\zone^n$. The distributional
query complexity $\mathsf D^\mu_\epsilon(f)$ is the
minimum depth of a deterministic decision tree $T$
such that
\(
    \Pr_{x\sim\mu}[T(x)\neq f(x)]\leq\epsilon.
\)
We write $\mathsf D^\mu(f)=\mathsf D^\mu_{1/3}(f)$.
\end{definition}

Recall that by Yao's minimax principle,
\(
    \mathsf R(f)=\max_{\mu}\mathsf D^\mu(f),
\)
where the maximum is over all distributions on
$\zone^n$.
Distributional query complexity under product
distributions has been studied in~\cite{HJR16,GJKK+18}.
More recently, Sanyal~\cite{Sanyal25} investigated
its relationship with randomized query complexity
and sabotage complexity.
\begin{definition}[Product distributional query complexity]
Let $f:\zone^n\to\zone$ be a Boolean function.
We define
\(
    \mathsf D^{\mathrm{prod}}(f)
    =\max_{\mu\text{ product}}\mathsf D^\mu(f),
\)
where the maximum is over all distributions $\mu$
on $\zone^n$ under which the input variables are
mutually independent.
\end{definition}

\begin{definition}[Randomized query complexity for
product distributions]
Let $f:\zone^n\to\zone$ be a Boolean function.
Define $\mathsf R^{\mathrm{prod}}(f)$ to be the
minimum $r$ such that there exists a distribution
$\mathcal T$ over deterministic decision trees
of depth at most $r$ with unlabelled leaves,
satisfying the following property.
For every product distribution $\mu$ over $\zone^n$,
the leaves of each tree in $\mathcal T$ can be
labelled such that
\(
    \Pr_{\substack{T\sim\mathcal T\\x\sim\mu}}
    [T(x)\neq f(x)]\leq\frac13.
\)
\end{definition}

\begin{definition}[Sabotage complexity
{\cite{BK18}}]
Let $f:\zone^n\to\zone$ be a Boolean function.
The sabotage complexity $\mathsf{RS}(f)$ is the
minimum $r$ such that there exists a randomized
query algorithm making at most $r$ queries
with the following property.
For every $x,y\in\zone^n$ satisfying $f(x)\neq f(y)$,
the algorithm, when run on $x$, queries a variable
$i\in[n]$ satisfying $x_i\neq y_i$ with probability
at least $2/3$.
\end{definition}

We use the bounded-error formulation of sabotage
complexity, which is equivalent up to constant
factors to the original definition in~\cite{BK18}.

\begin{lemma}[{\cite{Sanyal25}}]
For every total Boolean function $f$,
\(
    \mathsf D^{\mathrm{prod}}(f)
    \leq\mathsf R^{\mathrm{prod}}(f)
    \leq\mathsf R(f)
\)
and
\[
    \mathsf{RS}(f)
    =\widetilde{\Theta}(\mathsf R^{\mathrm{prod}}(f)).
\]
\end{lemma}

\begin{lemma}
\label{lem:Dprod_s}
For every total Boolean function $f$,
\(
    \mathsf D^{\mathrm{prod}}(f)=\Omega(\mathsf s(f)).
\)
\end{lemma}

\begin{proof}
Let $x$ be an input with $m=\mathsf s(f)$ sensitive
coordinates. Consider the product distribution obtained
by independently flipping each of these coordinates
with probability $1/m$, while keeping all other
coordinates fixed.

Consider a deterministic decision tree of depth $r$.
The input $x$ and every input obtained by flipping
exactly one unqueried sensitive coordinate of $x$
reach the same leaf, but have different function values.
Hence, the distributional error is at least
\(
    \min\left\{
        \left(1-\frac1m\right)^m,\,
        \frac{m-r}{m}\left(1-\frac1m\right)^{m-1}
    \right\}.
\)
For $r\leq m/20$ and sufficiently large $m$,
this quantity is greater than $1/3$.
Therefore, $\mathsf D^{\mathrm{prod}}(f)=\Omega(m)$.
\end{proof}

\begin{lemma}\label{lem:distributional}
Let $\fcs$ be our encoded cheat-sheet function with
$t=k^2$, and let $\mu$ be a distribution over its
inputs $(X,Y)$.
Suppose that there exists a set $H$ of $h$ cheat-sheet
variables such that $(X,Y_H)$ and $Y_{\overline H}$
are independent under $\mu$. Then,
\(
    \mathsf D^\mu(\fcs)
    =O\left(k\log^2 k+\frac{h}{k}\right).
\)
In particular,
\(
    \mathsf D^{\mathrm{prod}}(\fcs)
    =\Theta(k\log^2 k).
\)
\end{lemma}

\begin{proof}
Sample an assignment $Z$ to the variables in $\overline H$
according to the marginal distribution of $Y_{\overline H}$
under $\mu$, independently of $(X,Y)$.

Consider the restriction obtained by fixing the cheat-sheet
variables in $\overline H$ according to $Z$ and leaving
all other variables free. The number of free variables is
$L=k^2\ell+h$. By Lemma~\ref{lem:restriction}, we can
compute $\fcs(X,Y_H,Z)$ using
\(
    O\left(k\log^2 k+\frac{h}{k}\right)
\)
queries.

If the algorithm outputs $0$, we output $0$.
Otherwise, the algorithm identifies a valid cheat-sheet
cell in the sampled input. Since the address depends
only on $X$, this also identifies the correct cheat-sheet
cell in the original input $(X,Y)$. We verify this cell
using an additional $O(k\log^2 k)$ queries and output
$1$ if and only if it is valid.

Thus, the algorithm errs only when
$\fcs(X,Y)=1$ but $\fcs(X,Y_H,Z)=0$.
For a fixed assignment $(X,Y_H)=(x,y_H)$, let
\(
    p=\Pr[\fcs(X,Y)=1\mid (X,Y_H)=(x,y_H)].
\)
By the independence assumption, conditioned on
$(X,Y_H)=(x,y_H)$, the assignments $Y_{\overline H}$
and $Z$ are independent and identically distributed.
Hence, the conditional error probability is
$p(1-p)\leq 1/4$.

Averaging over $(X,Y_H)$ and $Z$, there exists a fixed
assignment $Z$ for which the resulting deterministic
algorithm has error probability at most $1/4$ under $\mu$.
This proves the desired distributional upper bound.

For every product distribution, the independence assumption
holds with $H=\emptyset$. Therefore,
\[
    \mathsf D^{\mathrm{prod}}(\fcs)=O(k\log^2 k).
\]

For the lower bound, consider a $1$-input to $\fcs$ in
which every copy of the base function is an all-one
input. The valid cheat-sheet cell then contains $\ell$
valid encodings of positive certificates. By the distance
property of the encoding, flipping any one of the
$s\ell$ encoding bits makes this cell invalid.
Consequently,
\(
    \mathsf{s}(\fcs)\geq s\ell=\Theta(k\log^2 k).
\)
The lower bound now follows from Lemma~\ref{lem:Dprod_s}.
\end{proof}

\begin{lemma}\label{lem:RS-lower}
Let $\fcs$ be our encoded cheat-sheet function with
$t=k^2$. Then,
\(
    \mathsf{RS}(\fcs)=\Omega(k^2).
\)
\end{lemma}

\begin{proof}
We construct a distribution over pairs of inputs to $\fcs$
having different function values.

First, sample $X'=(x'_1,\ldots,x'_\ell)$ by placing
exactly one $1$, uniformly and independently, in each
row of each $x'_i$. Independently, choose an address
$\alpha\in\{0,1\}^\ell$ uniformly at random.

Construct $X=(x_1,\ldots,x_\ell)$ from $X'$ as follows.
For every $i$ with $\alpha_i=1$, set $x_i=x'_i$.
For every $i$ with $\alpha_i=0$, choose a row uniformly
at random and replace its unique $1$ by $0$.
Clearly,
\[
    (f(x_1),\ldots,f(x_\ell))=\alpha.
\]

Construct the cheat-sheet assignment $Y^{(0)}$ by placing
valid certificate descriptions for $X$ in cell $Y_\alpha$,
setting all enable bits to $0$, and setting all other
cheat-sheet variables to $0$.
Let $Y^{(1)}$ be obtained from $Y^{(0)}$ by changing
the enable bit of $Y_\alpha$ to $1$.
Thus,
\(
    \fcs(X,Y^{(0)})=0
    \qquad\text{and}\qquad
    \fcs(X,Y^{(1)})=1.
\)
Since these two inputs differ in exactly one variable,
a sabotage algorithm must query the enable bit of
$Y_\alpha$ with constant probability.

Fix a deterministic decision tree making at most $Q$
queries, and consider its execution on the input
$(X',0)$, where all cheat-sheet variables are set to $0$.
We bound the probability that this execution queries a
variable on which $(X',0)$ and $(X,Y^{(0)})$ may differ.

Since $\alpha$ is uniform and independent of $X'$,
the probability that the decision tree queries any
variable belonging to $Y_\alpha$ is at most
\(
    \frac{Q}{t}=\frac{Q}{k^2}.
\)

Next, let $M$ denote the number of rows in $X'$ whose
unique $1$ is queried by the decision tree.
We claim that
\(
    \mathbb E[M]=O(Q/k).
\)
Indeed, among the first $k/2$ queries to any row,
conditioned on not having found its unique $1$,
the probability of finding it in the next query
is at most $2/k$. Hence, the expected number of rows
whose unique $1$ is found within their first $k/2$
queries is at most $2Q/k$.
Moreover, at most $2Q/k$ rows receive more than
$k/2$ queries. Consequently,
\(
    \mathbb E[M]\leq \frac{4Q}{k}.
\)

Since the rows modified in constructing $X$ are chosen
uniformly and independently of the execution on $(X',0)$,
the probability that the decision tree queries any of
the modified variables is at most
\[
    \frac{\mathbb E[M]}{k}
    \leq \frac{4Q}{k^2}.
\]

Unless one of the above two events occurs, the execution
of the decision tree on $(X,Y^{(0)})$ is identical to
its execution on $(X',0)$, and in particular it does
not query the enable bit of $Y_\alpha$.

Therefore, the probability that the decision tree queries
the variable on which $(X,Y^{(0)})$ and $(X,Y^{(1)})$
differ is at most
\(
    \frac{Q}{k^2}+\frac{4Q}{k^2}
    =\frac{5Q}{k^2}.
\)
By the minimax principle, any randomized decision tree
that queries a differing variable with constant
probability on every such pair must make $\Omega(k^2)$
queries. Hence,
\(
    \mathsf{RS}(\fcs)=\Omega(k^2).
\)
\end{proof}
\begin{lemma}\label{lem:prod}
Let $\fcs$ be our encoded cheat-sheet function with $t=k^2$.
Then,
\(
    \mathsf D^{\mathrm{prod}}(\fcs)
    =\Theta(k\log^2 k),
\)
and for every
$\mathcal M\in\{\mathsf R,\mathsf{RS},
\mathsf R^{\mathrm{prod}}\}$,
\(
    \mathcal M(\fcs)
    =\widetilde{\Theta}(k^2)
    =\widetilde{\Theta}
    \left(\mathsf D^{\mathrm{prod}}(\fcs)^2\right).
\)

Moreover, let $\mu$ be any distribution over the inputs
$(X,Y)$ of $\fcs$. Suppose that there exists a set $H$
of $h$ cheat-sheet variables such that $(X,Y_H)$ and
$Y_{\overline H}$ are independent under $\mu$.
Then,
\[
    \mathsf D^\mu_{1/3}(\fcs)
    =O\left(k\log^2 k+\frac{h}{k}\right).
\]
\end{lemma}

\begin{proof}
By Lemma~\ref{lem:distributional}, we have
\(
    \mathsf D^{\mathrm{prod}}(\fcs)
    =\Theta(k\log^2 k).
\)
Furthermore, Lemma~\ref{lem:RS-lower} establishes that
$\mathsf{RS}(\fcs)=\Omega(k^2)$.

Recall that for any total Boolean function $g$,
$\mathsf{RS}(g)=O(\mathsf R^{\mathrm{prod}}(g))$
\cite[Theorem~3]{Sanyal25}.
Combining this with
\(
    \mathsf R^{\mathrm{prod}}(g)
    \leq \mathsf R(g)
    \leq \mathsf D(g),
\)
and using Lemma~\ref{lem:D}, which gives
$\mathsf D(\fcs)=O(k^2\log k)$, we obtain
\(
    \Omega(k^2)\leq\mathcal M(\fcs)
    \leq O(k^2\log k)
\)
for every
$\mathcal M\in\{\mathsf R,\mathsf{RS},
\mathsf R^{\mathrm{prod}}\}$.
The desired separations now follow from
$\mathsf D^{\mathrm{prod}}(\fcs)=\Theta(k\log^2 k)$.

The moreover part follows directly from
Lemma~\ref{lem:distributional}.
\end{proof}
%==================================================================================

\begin{proof}[Proof of Theorem~\ref{thm:prod-separation}]
The result follows immediately from
Lemma~\ref{lem:prod}.
\end{proof}

\begin{observation}
\label{obs:correlated}
The distributional upper bound of
Lemma~\ref{lem:distributional} extends beyond product
distributions. In particular, if $h=O(k^2\log^2 k)$,
then
\(
    \mathsf D^\mu(\fcs)=O(k\log^2 k).
\)
\end{observation}

%Note that the product-distributional upper bound does not essentially require the distance property of our certificate encoding, since fixing all cheat-sheet variables determines every certificate description. However, when some cheat-sheet variables are left free, the distance property allows us to bound the number of cells containing ambiguous certificate descriptions. This is precisely what enables the improved dependence on $h$ in Observation~\ref{obs:correlated}.
%******************************************************

\section*{AI Usage Statement}
The function constructions in this work were developed by the author, and ChatGPT was used to assist in checking their correctness. Specifically, ChatGPT suggested tightening the constant to $16,17$ from a larger constant initially used by the authors, and proposed alternative proof arguments that in some cases saved logarithmic factors. Although several of these arguments could be presented in a self-contained manner, we have aligned our presentation closely with prior work and attributed existing results wherever applicable. The author will try to make a list of candidate examples that will work for the same result. ChatGPT suggested the application presented in this paper (GPT-6 Astra). Finally, the author used GPT-6.2 Sol, Gemini Neon substantially to improve clarity, representation, grammar, and language set-up. All mathematical arguments, constants, and references have been independently verified by the author, who take full responsibility for the correctness and content of this manuscript.

\bibliography{ref}
\appendix
\section{Randomized query complexity}
\label{app:randomized}
We now establish a stronger lower bound on the bounded-error
randomized query complexity of $\fcs$, which also yields
a lower bound on its zero-error randomized query complexity.
Unlike the argument in Section~5, which uses $t=k^{20}$
cheat-sheet cells, here we show that $t=k^2$ suffices.
Moreover, our direct argument removes the logarithmic loss
in the randomized lower bound, thereby improving the
polylogarithmic factor in the condensation bound.

%We now establish a lower bound on the bounded-error randomized query complexity of $\fcs$. This immediately gives a lower bound on its zero-error randomized query complexity as well. The goal of this section is to show that we can also work with $t=k^2$ many cheat sheets and in that case we will get an logarithmic save in the condensation bound. 

We begin with the following observation.

\begin{lemma}\label{lem:witness-discovery}
Let $Z=(z_1,\ldots,z_\ell)$, where each
$z_i\in\zone^{k\times k}$ is sampled independently
by placing exactly one $1$ uniformly at random in
each row, independently of all other rows.
Let $A$ be a randomized query algorithm making at
most $T$ queries to $Z$.

Let $H$ denote the number of rows, across all
$\ell$ matrices, in which $A$ queries the unique $1$.
Then
\[
    \mathbb E[H]\leq \frac{2T}{k+1}.
\]
\end{lemma}

\begin{proof}
Fix a row of one of the matrices, the values of
all variables outside this row, and the random
coins of $A$.

Suppose that when all queries to this row are
answered $0$, the algorithm queries $r$ distinct
positions in the row. We may assume, without loss
of generality, that the algorithm never queries
the same variable twice.

Let $Q$ denote the number of queries made to this
row and let $I$ be the indicator random variable
for the event that the algorithm queries its
unique $1$.

Since the position of the unique $1$ is uniformly
distributed over $[k]$, we have
\[
    \mathbb E[I]=\frac{r}{k}.
\]

If the unique $1$ occurs at the $j$th position
in the query order, the algorithm makes at least
$j$ queries to this row. Otherwise, if the unique
$1$ lies outside these $r$ positions, the algorithm
makes exactly $r$ queries to this row.
Consequently,
\begin{align*}
    \mathbb E[Q]
    &\geq \frac{1}{k}
    \left(\sum_{j=1}^{r}j+(k-r)r\right)\\
    &=\frac{r(2k-r+1)}{2k}\\
    &\geq \frac{r(k+1)}{2k}\\
    &=\frac{k+1}{2}\mathbb E[I].
\end{align*}

Averaging over the random coins of $A$ and the
variables outside the row, and summing over all
$\ell k$ rows, we obtain
\[
    T\geq \frac{k+1}{2}\mathbb E[H].
\]
This proves the lemma.
\end{proof}

\begin{lemma}\label{lem:randomized}
Let $\fcs$ be the cheat-sheet function of
Definition~\ref{def:cs} with $t=k^2$. Then
\[
    \mathsf R(\fcs)=\Omega(k^2)
    \qquad\text{and}\qquad
    \mathsf R_0(\fcs)=\Omega(k^2).
\]
\end{lemma}

\begin{proof}
Let $A$ be a randomized query algorithm computing
$\fcs$ with error at most $1/3$ and making at most
$T$ queries.

We first show that on any input $(X,Y)$ with all
the cheat-sheet variables set to $0$, the algorithm
must query the cell indexed by
$\alpha=f(x_1)\cdots f(x_\ell)$ with probability
at least $1/3$.

Indeed, since all the enable bits are set to $0$,
we have $\fcs(X,Y)=0$.
On the other hand, by modifying only the cell
$Y_\alpha$, we can obtain an input $(X,Y')$
such that $\fcs(X,Y')=1$.

Consider the executions of $A$ on these two inputs
using the same random coins. The two executions
are identical until a variable in $Y_\alpha$
is queried. Since $A$ computes $\fcs$ with error
at most $1/3$, we have
\begin{equation}\label{eq:true-cell}
    \Pr[A\text{ queries }Y_\alpha
    \text{ on }(X,Y)]\geq\frac13.
\end{equation}

We now describe a distribution on the address
part of the input.

Let $Z=(z_1,\ldots,z_\ell)$ be sampled according
to the distribution in
Lemma~\ref{lem:witness-discovery}.
Independently for each $i\in[\ell]$, choose a
uniformly random row $j_i\in[k]$ and a uniformly
random bit $b_i\in\zone$, independently of $Z$.

Construct $X=(x_1,\ldots,x_\ell)$ as follows.

\begin{itemize}
    \item If $b_i=1$, set $x_i=z_i$.
    \item If $b_i=0$, obtain $x_i$ from $z_i$
    by changing the unique $1$ in row $j_i$
    to $0$.
\end{itemize}

Observe that $f(x_i)=b_i$ for every $i\in[\ell]$.
Thus, the address $\alpha=b_1\cdots b_\ell$
is uniformly distributed over $\zone^\ell$.

Set all the cheat-sheet variables to $0$.
Consider the executions of $A$ on $(Z,Y)$ and
$(X,Y)$ using the same random coins.

Let $H_i$ denote the number of rows in $z_i$
in which $A$ queries the unique $1$ during its
execution on $(Z,Y)$, and let
$H=\sum_{i=1}^{\ell}H_i$.
By Lemma~\ref{lem:witness-discovery},
\(
    \mathbb E[H]\leq\frac{2T}{k+1}.
\)
Here, queries to the all-zero cheat-sheet cells
can be simulated without making any queries.

For each $i\in[\ell]$, the choice of $j_i$ and
$b_i$ is independent of the execution of $A$
on $(Z,Y)$.
Hence, the probability that this execution queries
a variable in $z_i$ whose value differs in $x_i$
is
\[
    \frac{\mathbb E[H_i]}{2k}.
\]

By a union bound, the probability that the two
executions differ is at most
\begin{align*}
    \sum_{i=1}^{\ell}\frac{\mathbb E[H_i]}{2k}
    &=\frac{\mathbb E[H]}{2k} \\
    &\leq\frac{T}{k(k+1)}.
\end{align*}

Furthermore, since the execution of $A$ on $(Z,Y)$
is independent of the uniformly random address
$\alpha$, and $A$ queries at most $T$ distinct
cheat-sheet cells, we have
\[
    \Pr[A\text{ queries }Y_\alpha
    \text{ on }(Z,Y)]\leq\frac{T}{t}.
\]

Combining the above observations, we obtain
\begin{align*}
    \Pr[A\text{ queries }Y_\alpha
    \text{ on }(X,Y)]
    &\leq \frac{T}{t}+\frac{T}{k(k+1)}\\
    &\leq \frac{2T}{k^2}.
\end{align*}

Together with~\eqref{eq:true-cell}, this implies
\(
    \frac13\leq\frac{2T}{k^2}.
\)
Consequently, $T\geq k^2/6$, establishing that
$\mathsf R(\fcs)=\Omega(k^2)$. Finally, since
$\mathsf R(\fcs)=O(\mathsf R_0(\fcs))$,
we obtain $\mathsf R_0(\fcs)=\Omega(k^2)$.
\end{proof}
\end{document}